\documentclass[10pt, conference, letterpaper]{IEEEtran}

\IEEEoverridecommandlockouts
\usepackage{cite}
\usepackage{threeparttable}  
\usepackage{amsmath, amsfonts}
\usepackage{algorithmic}
\usepackage{graphicx}
\usepackage{textcomp}
\usepackage{xcolor}
\usepackage{booktabs}
\usepackage{cleveref}

\usepackage{bm}

\DeclareMathOperator*{\argmax}{arg\,max}

\def\Bcal{{\mathcal{B}}}

\def\Ical{{\mathcal{I}}}

\def\Ncal{{\mathcal{N}}}
\def\Ocal{{\mathcal{O}}}

\def\Ycal{{\mathcal{Y}}}

\def\Pbb{{\mathbb{P}}}

\def\tbm{{\bm{t}}}

\def\ybm{{\bm{y}}}

\def\Ibf{{\mathbf{I}}}

\def\b0{{\mathbf{0}}}

\def\ybf{{\mathbf{y}}}

\newtheorem{theorem}{Theorem}[section]
\newtheorem{proposition}[theorem]{Proposition}

\def\BibTeX{{\rm B\kern-.05em{\sc i\kern-.025em b}\kern-.08em
    T\kern-.1667em\lower.7ex\hbox{E}\kern-.125emX}}

\begin{document}

\title{
ACS-Boot: Efficient Randomized Smoothing for Robustness Certification on Resource-Constrained Edge Devices

}

\author{
Miao Lin$^{1}$, Junrui Zhang$^{1}$, Jian Li$^{1}$, Feng Yu$^{2}$, Lusi Li$^{1}$, Chunsheng Xin$^{3}$, Hongyi Wu$^{4}$ and Rui Ning$^{1}$ \\[0.6em]
$^{1}$Department of Computer Science, Old Dominion University, Norfolk, VA, USA \\
$^{2}$Department of Mathematical Sciences, University of Texas at El Paso, El Paso, TX, USA \\
$^{3}$Department of Computer Science, Iowa State University, Ames, IA, USA \\
$^{4}$Department of Electrical and Computer Engineering, University of Arizona, Tucson, AZ, USA
}
\maketitle 

\begingroup
\renewcommand{\thefootnote}{}
\footnotetext{%
    \noindent\rule{0.4\columnwidth}{0.4pt}\\[3pt]
    \raggedright
    Published in IEEE INFOCOM 2026.\\
    DOI: 10.1109/INFOCOM59046.2026.11571679.\\
    \copyright~2026 IEEE.
    Personal use of this material is permitted.
    Permission from IEEE must be obtained for all
    other uses, in any current or future media,
    including reprinting/republishing this material
    for advertising or promotional purposes,
    creating new collective works, for resale or
    redistribution to servers or lists, or reuse
    of any copyrighted component of this work
    in other works.
}
\endgroup

\begin{abstract}
Randomized smoothing (RS) is a widely adopted certified defense offering provable robustness against adversarial attacks. Its plug-and-play nature, which requires only black-box access to the model, makes it well suited for protecting compressed and compiled models deployed on on-device platforms. However, its computational expense due to extensive Monte Carlo (MC) sampling limits practical deployment on resource-constrained platforms. We address this limitation by introducing the Agresti–Coull Style Studentized Bootstrap (ACS-Boot) interval, a computationally efficient alternative to the conventional Clopper--Pearson interval used in RS. ACS-Boot significantly reduces the sample complexity required to achieve comparable robustness guarantees, enabling certification at substantially lower cost. Experiments on MNIST, CIFAR-10, and ImageNet demonstrate that ACS-Boot maintains robust certification accuracy while cutting sample numbers by up to 20 times, achieving inference speed-ups of 20-24 times. Notably, under equal sampling budgets, ACS-Boot certifies up to 34\% larger $\ell_2$ perturbations, especially in low-sample regimes. We also provide theoretical insights into how the certified radius scales with sample size. Moreover, we validate ACS-Boot on edge and mobile devices, including Raspberry Pi and Google Pixel smartphones, achieving comparable certification accuracy with 10 times fewer samples and up to 10-fold faster inference, highlighting its real-world deployability.

\end{abstract}


\section{Introduction}
Deep neural networks (DNNs) have demonstrated extraordinary capabilities across diverse application domains, such as image classification and autonomous systems~\cite{rokh2023comprehensive, torfi2020natural, dong2024android}. Consequently, their deployment on resource-limited edge and on-device computing platforms, such as smartphones, embedded systems, and IoT devices, has rapidly increased to enable real-time inference and improved data privacy. Nonetheless, the pervasive deployment of DNNs on these devices significantly elevates the risk and potential impact of adversarial attacks. These attacks strategically introduce imperceptible perturbations to inputs, aiming to manipulate model predictions and compromise the safety, privacy, and reliability of critical edge-based applications. This threat is particularly severe for edge and on-device computing due to the devices' frequent deployment in sensitive tasks (e.g., healthcare monitoring, facial recognition for security, autonomous navigation) and limited computational capacity to implement comprehensive security mechanisms~\cite{zhang2021survey, wang2022adversarial}.

To mitigate adversarial risks, a variety of empirical defense mechanisms have been proposed, with adversarial training emerging as one of the most effective strategies~\cite{madry2017towards, wong2020fast}. In addition, heuristic defenses including input preprocessing~\cite{song2017pixeldefend} and adversary detection~\cite{chen2018detecting, gao2019strip, deng2021libre} provide lightweight protection. While these methods have achieved notable success against specific threat models, they lack worst-case performance guarantees and often fail when confronted with stronger or adaptive adversaries~\cite{zhong2025sacfl, tramer2020adaptive,liu2022practical}, perpetuating a cat-and-mouse game between attacks and defenses. To overcome this limitation, certified defenses~\cite{gowal2018effectiveness, chiang2020certified, wong2018scaling,cisse2017parseval} have gained increasing interest due to their ability to offer provable robustness guarantees under bounded adversarial perturbations.

Among certified defenses, randomized smoothing (RS) is notable for its generality, scalability, and plug-and-play applicability. RS certifies robustness by aggregating predictions over numerous noise-perturbed inputs through extensive MC sampling, requiring only black-box input-output access to the target model. This feature is particularly advantageous for edge and on-device computing environments, where models are often compressed, compiled, and IP-protected, preventing internal modifications or white-box access. However, the computational demands of RS often necessitate tens of thousands of inference runs per input under the conservative Clopper–Pearson interval~\cite{clopper1934use, salman2019provably, jeong2020consistency}, posing a significant bottleneck for deployment on edge and mobile platforms. For instance, certifying a single CIFAR-10 image on a Raspberry Pi 4 takes on average 2.30 hours. Such extensive computations not only degrade user experience due to latency but also exceed the limited computational budgets of edge devices.

Previous approaches attempting to reduce the computational overhead have proposed input-specific adaptive sampling~\cite{chen2022input} or regularization strategies to reduce or justify the sample size required for certification \cite{feng2020regularized}. Despite improvements, these methods either compromise accuracy due to introduced bias or only modestly reduce computational demands, thus remaining impractical for deployment on highly constrained devices.

To address these challenges and significantly enhance the efficiency of RS, we propose employing the Agresti–Coull Style Studentized Bootstrap (ACS-Boot) interval for robust certification. The ACS-Boot interval combines bootstrap resampling with Agresti-Coull \cite{brown2001interval} adjustments to provide accurate, stable confidence intervals even with limited samples. Although previously studied in statistical contexts, \textit{we are the first to adapt and integrate the ACS-Boot method specifically within the RS framework.} Unlike Clopper-Pearson, which often underestimates certified robustness radii and demands large sample sizes, our ACS-Boot method achieves tighter, more precise intervals using significantly fewer samples, drastically reducing certification cost. Additionally, by incorporating the Agresti-Coull correction, our approach handles edge cases such as perfect classification effectively, thus avoiding unrealistic robustness claims.

Our empirical studies demonstrate that ACS-Boot achieves robust certification accuracy comparable to traditional methods while significantly decreasing computational overhead. Specifically, we achieve reductions in required sample sizes of up to 20 times, translating into inference speed-up of up to 24 times. Critically, we validate our approach through practical deployments on popular edge platforms such as Raspberry Pi and mobile devices (Google Pixel smartphones), illustrating its suitability for resource-constrained real-world scenarios.

Our contributions are summarized as follows:
\begin{itemize}
    \item We introduce the ACS-Boot method as a novel and efficient interval estimation approach for RS, achieving up to 20 times fewer samples, 24 times faster inference, and up to 34\% larger certified radii under equal sampling budgets, making it especially suitable for resource-constrained deployment.  especially suitable for deployment on resource-constrained devices.
    \item 
    We establish a formal characterization of the convergence behavior between sample size $n$ and certified robustness radius $R$ under the ACS-Boot framework. Our analysis demonstrates that while ACS-Boot achieves the same $\mathcal{O}(n^{-1/2})$ convergence rate as the conventional normal approximation, it offers superior stability properties. 
    
    \item We empirically validate the practicality and effectiveness of our ACS-Boot method on resource-constrained platforms, including Raspberry Pi and Google Pixel smartphones, achieving comparable certification accuracy with 10 times fewer samples and up to 10 times faster inference, highlighting its real-world deployability.
\end{itemize}

\section{Related Work}

\subsection{Adversarial Attacks}

While deep neural networks (DNNs) have achieved impressive performance across numerous vision tasks, they are notably vulnerable to adversarial attacks—small, often imperceptible perturbations crafted to mislead the model~\cite{zhang2021survey, wang2022adversarial}. A widely studied class of attacks imposes a norm-bound constraint, allowing perturbations within a prescribed $\ell_p$-norm budget~\cite{shafahi2019adversarial}. Canonical examples include the Fast Gradient Sign Method (FGSM)~\cite{goodfellow2014explaining}, its iterative variant IFGSM, and Projected Gradient Descent (PGD), which generate perturbations over the entire image~\cite{madry2017towards}.

However, such global perturbations are less representative of physical-world adversaries, who are often limited to modifying only a portion of an object or scene. To address this, localized \emph{patch attacks} have been proposed, in which a constrained region of the input is altered to cause misclassification~\cite{brown2017adversarial, radanliev2023adversarial, tao2023hard}. These attacks have demonstrated high effectiveness in both digital and real-world scenarios~\cite{lee2019physical}, posing significant challenges to standard classifiers.

\subsection{Empirical Defenses}

To counter adversarial threats, a range of empirical defenses have been explored, including adversarial training~\cite{madry2017towards}, input transformations~\cite{song2017pixeldefend}, adversary detection~\cite{chen2018detecting, gao2019strip, deng2021libre}, and model regularization~\cite{pan2023asset, wang2019neural}. Among these, adversarial training, in which models are explicitly trained on adversarial examples, has emerged as one of the most effective techniques for improving robustness.

Nevertheless, most empirical defenses are heuristic in nature and lack formal guarantees. Many have been shown to fail under stronger or adaptive attacks~\cite{ zhong2025sacfl, uesato2018adversarial, tramer2020adaptive,liu2022practical}, highlighting the need for more principled, verifiable approaches.

\subsection{Certified Defenses}

Certified defenses aim to provide formal robustness guarantees against adversarial perturbations, regardless of the attacker's strategy. These methods aim to compute either the exact minimum or a provable lower bound on the perturbation required to change a model's prediction. Classical approaches include interval bound propagation~\cite{gowal2018effectiveness, chiang2020certified}, dual network verification~\cite{wong2018scaling}, Lipschitz constant estimation~\cite{cisse2017parseval} and convex relaxations~\cite{wong2018provable}. These methods offer theoretical soundness but often face limitations in scalability and compatibility with large-scale architectures or datasets.

\subsection{Randomized Smoothing (RS)}
RS has emerged as a scalable and architecture-agnostic certified defense. It constructs a smoothed classifier by assigning labels based on the majority vote over multiple noisy versions of the input, typically corrupted with Gaussian noise.~\cite{lecuyer2019certified} found such a procedure yields lower bounds on the perturbation required to cause misclassification under $\ell_1$ and $\ell_2$ norms. Following this,~\cite{cohen2019certified} formalized the first certification framework and provided probabilistic robustness guarantees for classifiers smoothed with Gaussian noise using the Neyman–Pearson lemma~\cite{neyman1933ix}.  Since then, RS has been extended to support a broader range of $\ell_p$ norms and geometric transformations, further enhancing its applicability~\cite{yang2020randomized}.

Despite its generality and simplicity, RS suffers from a critical bottleneck: high computational cost at inference time. This inefficiency primarily stems from the need to estimate a lower bound on the probability that the smoothed classifier predicts the correct label. Because this estimation relies on MC sampling and conservative one-sided confidence intervals, such as the Clopper–Pearson interval~\cite{clopper1934use}, a large number of samples is often required to ensure reliable certification. As a result, RS can become prohibitively expensive, especially in resource-constrained or real-time environments.

Several improvements have been proposed to address this efficiency challenge~\cite{seferis2024estimating}.~\cite{chen2022input} proposed input-specific sampling to reduce the number of required samples dynamically.~\cite{feng2020regularized} introduced regularized training to improve noise tolerance, though this may introduce bias and degrade natural accuracy. However, the method primarily focuses on the trade-off between average certified radius and runtime, which may overlook the minimum robustness guarantees for decision-boundary or hard-to-classify samples.

\section{Preliminaries}

In this section, we introduce the necessary preliminaries underlying RS and robustness certification, highlighting the fundamental concepts and methods that enable us to build robust classifiers against adversarial perturbations. We first review the basic principles and formal definitions of RS and explain how the robustness radius is derived and interpreted (\Cref{sec:rs}). Next, we describe practical algorithms used in implementing RS, specifically focusing on the estimation of confidence intervals(\Cref{sec:bi_prop_ci}). Finally, we provide an overview and comparison of various binomial proportion confidence interval methods, discussing their strengths, limitations, and practical implications in robustness certification.

\subsection{RS and Robustness Certification}\label{sec:rs}

RS~\cite{cohen2019certified, yang2020randomized} is a technique for constructing a certifiably robust classifier from any base classifier \( f: \mathbb{R}^d \rightarrow \mathcal{Y} \), where \( \mathcal{Y} = \{1, \dots, k\} \) is the set of class labels. The smoothed classifier \( g \) is defined as:
\begin{equation}\label{eq:smooth_g}
    g(x) = \arg\max_{c \in \mathcal{Y}} \mathbb{P}(f(x + \epsilon) = c), \quad \epsilon \sim \mathcal{N}(0, \sigma^2 \Ibf),
\end{equation}
meaning that \( g(x) \) returns the class most frequently predicted by \( f \) when the input \( x \) is perturbed by isotropic Gaussian noise.
Let $p_A$ and $p_B$ denote the probabilities of the most probable class $c_A$ and the ``runner-up" class, respectively, as predicted by the model $f(x+\varepsilon)$. The smoothed classifier $g(x+\delta)$ outputs the class $c_A$ if $\|\delta\|_2<\frac{\sigma}{2}(\Phi^{-1}({p_A})-\Phi^{-1}({p_B}))$ where the certified radius usually takes the form of $R=\frac{\sigma}{2}(\Phi^{-1}(\underline{p_A})-\Phi^{-1}(\overline{p_B}))$~\cite{cohen2019certified}. Here $\underline{p_A},\overline{p_B}$ are the lower and upper bounds of $p_A$ and $p_B$, respectively. If we further assume $\underline{p_A}>0.5$, the certified radius becomes $\sigma\Phi^{-1}(\underline{p_A})$. 

\begin{proposition}[Theorem 1 \cite{cohen2019certified}]\label{prop:radius}
    Suppose $\underline{p_A}\in (\frac{1}{2},1]$ satisfied $\Pbb(f(x + \varepsilon) = c_A)\geq \underline{p_A}$. Then $g(x+\delta)=c_A$ for all $\|\delta\|_2<R$ where $R=\sigma\Phi^{-1}(\underline{p_A})$.
\end{proposition}

\begin{figure}[htbp]
    \centering
    \includegraphics[width=0.48\textwidth]{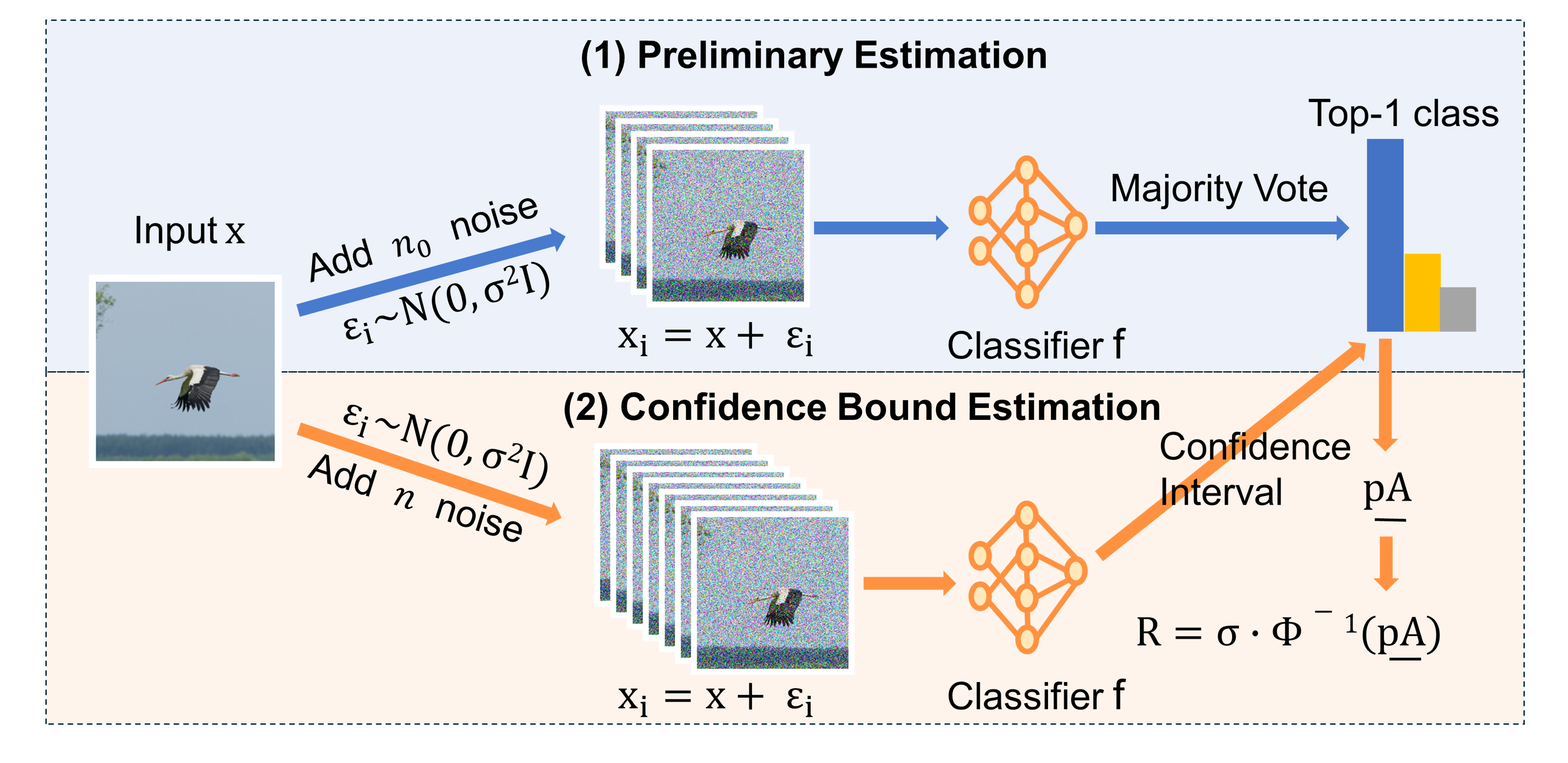}
    \caption{
    Overview of the RS procedure. 
\textbf{(1) Preliminary Estimation:} Gaussian noise is added to the input \( x \) to generate \( n_0 \) noisy samples \( x_i = x + \epsilon_i \), where \( \epsilon_i \sim \mathcal{N}(0, \sigma^2 I) \). These samples are passed through the base classifier \( f \), and the most frequent prediction is selected as the estimated top-1 class \( c_A \) via majority voting. 
\textbf{(2) Confidence Bound Estimation:} A larger set of \( n \) noisy samples is then generated and classified by \( f \). The proportion of predictions matching \( c_A \) is used to compute the lower confidence bound \( \underline{p_A} \), from which the certified radius is derived as \( R = \sigma \cdot \Phi^{-1}(\underline{p_A}) \).
    }
    \label{fig:randomized_smoothing}
\end{figure}

In practice, since the probability $p_A$ is intractable and the top-1 class $c_A$ is unknown, the robustness radius $R$ cannot be directly computed. Therefore, certifying the robustness of $g$ involves two key steps: \textbf{(1)} determining the top-1 class $c_A$, and \textbf{(2)} estimating the lower bound $\underline{p_A}$ 
of the class probability. The certification procedure is illustrated in~ \Cref{fig:randomized_smoothing}.

Step \textbf{(1)} can be performed efficiently using only a small number of samples to estimate $c_A$. Following the approach in \cite{cohen2019certified}, we generate $n_0$ noisy samples $x_i = x + \varepsilon_i$, where $\varepsilon_i \sim \mathcal{N}(0, \sigma^2 \mathbf{I})$, and collect the predicted labels $f(x+\varepsilon_i) \in \mathcal{Y}$. The estimated class $c_A$ is determined as the most frequently predicted label, with its count denoted by $k_A$. 
Formally, we have the following:
\begin{align*}
    c_A & = \argmax_{c\in\Ycal} \Big|\big\{f(x+\varepsilon_i)=c\big\}\Big|, \\
    k_A & = |\{i:f(x + \varepsilon_i) = c_A\}|.
\end{align*}

We address Step \textbf{(2)} using a similar sampling-based approach as in Step \textbf{(1)}, generating noisy samples to estimate the required probabilities. However, this step introduces a critical subtlety: the probability $p_A = \Pbb(\omega_A)$ itself is a random variable, where $\omega_A := \big(f(x+\varepsilon)=c_A\big)$ denotes the event that the perturbed input $x+\varepsilon$ is classified as class $c_A$.
For each sample $x_i$, we observe only the binary outcome $\omega_A^i:=\big(f(x_i+\varepsilon)=c_A\big)$, while the underlying probability $p_A^i=\Pbb(\omega_A^i)$ remains latent and random. This formulation reduces the problem to analyze $n$ independent Bernoulli trials with success probabilities $p^1_A,\ldots,p_A^n$ where each $p^i_A$ is unobserved but satisfies $p^i_A\geq \underline{p_A}$. Given $k_A$ observed successes out of $n$ trials, our objective is to derive a robust estimate for the lower bound $\underline{p_A}$. 

To ensure with high confidence that $\underline{p_A}$ is not overestimated, a lower confidence bound for $\underline{p_A}$ is usually considered. For example, a one-sided Clopper-Pearson lower confidence interval for $\underline{p_A}$ is adopted~\cite{cohen2019certified,clopper1934use}. For a confidence level $1-\alpha$, the lower bound is given by
\begin{align}\label{eq:CP_lower}
    \widehat{\underline{p_A}}^{\text{CP}}=\Bcal^{-1}\left(\tfrac{\alpha}{2}; k_A, n - k_A + 1\right),
\end{align}
where $\Bcal(q;a,b)$ is the $q$-th quantile of a Beta distribution $\text{Beta}(a,b)$. 

An important observation is that the sample sizes required for Step (1) (identifying the top class $c_A$) and Step (2) (estimating its lower-confidence probability bound $\underline{p_A}$) differ significantly. While Step (1) only requires a small number of samples, Step (2) demands a much larger number to ensure statistical reliability.
To reduce computational costs, a two-stage sampling strategy is commonly employed:
\begin{enumerate}
    \item \textbf{Preliminary Estimation:} First, a smaller set of $n_0$ noisy samples is used to estimate $c_A$.
    \item \textbf{Confidence Bound Estimation:} Once $c_A$ is determined, a larger set of $n$ noisy samples is drawn to compute the lower confidence bound ${\underline{p_A}}$.
\end{enumerate}
If ${\underline{p_A}} > 0.5$, the smoothed classifier returns $c_A$ with certified robustness; otherwise, it abstains.

While theoretically sound, this approach introduces \textbf{significant computational overhead}, as $n$ typically ranges from $10,000$ to $100,000$ samples. This becomes particularly burdensome when dealing with large-scale datasets or deploying models on resource-constrained devices (e.g., smartphones, Raspberry Pi).

\subsection{Binomial Proportion Confidence Intervals}\label{sec:bi_prop_ci}
As discussed, the core of practical robustness certification relies heavily on the estimation of confidence intervals for binomial proportions. The accuracy and reliability of these intervals significantly influence the resulting certified robustness radius. Thus, we next introduce several prominent methods for constructing binomial confidence intervals, analyzing their theoretical properties and practical performance implications in the context of RS.

The lower confidence bound $\widehat{\underline{p_A}}^{\text{CP}}$ in \eqref{eq:CP_lower} based on the one-sided Clopper-Pearson confidence interval simplifies the model by making an implicit assumption that all $p_A^i$ are equal to some constant $p\in(0,1)$ (i.e., $p_A^1=\ldots=p_A^i=p$). Under this assumption, $k$ follows a binomial distribution $\text{Binomial}(n,p)$, reducing the problem to interval estimation for a binomial proportion where this proportion refers to the ratio of the number of successes to the total number of trials in a binomial experiment. 

\noindent\textbf{Wald Interval.} 
A standard approach for constructing a binomial confidence interval is based on the normal approximation to the binomial distribution, derived from the de Moivre--Laplace theorem~\cite{de2020doctrine} (the original binomial version of the Central Limit Theorem). Let $\hat{p} = k/n$ denote the observed proportion of successes. The normal approximation interval, often referred to as the Wald interval, is given by:
\begin{align}\label{eq:Wald_interval}
    \Ical_{\text{Wald}} = \hat{p} \pm z_{\alpha/2} \sqrt{\frac{\hat{p}(1 - \hat{p})}{n}}.
\end{align}
However, the Wald interval suffers from two major limitations: \textit{(a) poor coverage when $\hat{p}$ approaches $0$ or $1$; (b) oscillating coverage probability, even for large $n$, as both $p$ and $n$ vary}~\cite{brown2001interval}.

\noindent \textbf{Clopper–Pearson Interval.}
The Clopper-Pearson interval is constructed by inverting the equal-tailed binomial test, providing an exact confidence interval derived directly from the binomial distribution. When $k$ successes are observed in $n$ trials, the $1-\alpha$ Clopper-Pearson interval~\cite{clopper1934use} is given by:
\begin{align}\label{eq:CP_interval}
    \resizebox{\linewidth}{!}{$
    \Ical_{\text{CP}} = \left[\Bcal\left(\tfrac{\alpha}{2}; k_A, n - k_A + 1\right),\Bcal\left(1-\tfrac{\alpha}{2}; k_A+1, n - k_A\right) \right],
    $}
\end{align}
where $\Bcal(q; a, b)$ denotes the $q$-th quantile of the $\text{Beta}(a, b)$ distribution.

While the Clopper-Pearson interval guarantees nominal coverage (i.e., the true coverage probability is always $\geq 1-\alpha$), it is often \textit{excessively conservative}. For any fixed $p$, the actual coverage can significantly exceed $1-\alpha$ unless $n$ is very large, resulting in unnecessarily wide intervals. This conservatism also explains why numerous samples are required when using the Clopper-Pearson lower confidence bound in certified robustness. 

\noindent \textbf{Agresti--Coull Interval.} 
The Agresti--Coull interval improves the Wald method by adding pseudo-counts to correct small-sample bias. This interval is the ``add 2 successes and 2 failures'' interval in \cite{agresti1998approximate}. Let $\tilde{p} = (k+2)/(n+4)$ be the biased proportion of successes. The Agresti--Coull interval is defined by:  
\[
\Ical_{\text{AC}} = \tilde{p} \pm z_{\alpha/2} \cdot \sqrt{ \frac{ \tilde{p}(1 - \tilde{p}) }{ n + 4 } }.
\]  
This yields more stable and accurate coverage than the Wald interval, especially when $p$ approaches $0$ or $1$. However, the \textit{oscillation phenomenon} still persists for the Agresti--Coull interval~\cite{mantalos2008interval}.

\noindent \textbf{Bootstrap--$\tbm$ Interval.} To improve the coverage of confidence intervals, an alternative approach is bootstrapping. One of the key advantages of the bootstrap method is its simplicity—it provides a straightforward way to estimate standard errors and construct confidence intervals for complex estimators.
The bootstrap method can also be applied to construct confidence intervals for binomial proportions. While the general theory of bootstrap confidence intervals is discussed in \cite{efron1994introduction}, we briefly outline the bootstrap percentile-$t$ method in the context of binomial proportions.

Let $Y = \{\ybf_1, \ldots, \ybf_n\}$ be an i.i.d. sample from $\text{Bernoulli}(p)$, where $\ybf_i=\mathbf{1}[f(x_i)=c_A]$ (with an assumption that $p_A^i=p$ for all $i$). 
Define the Studentized statistic $T_n=(\hat{p}-p)/\widehat{se}$ where $\hat{p} = k/n$ is the sample proportion and $\widehat{se}(\hat{p}) = \sqrt{\hat{p}(1 - \hat{p}) / n}$ is the sample standard error (SE). For the bootstrap procedure, let $Y^{*} = \{\ybf_1^{*}, \ldots, \ybf_n^{*}\}$ be a bootstrap dataset, where each $\ybf_i^{*}$ is sampled with replacement from the original data $Y=\{\ybf_i\}_{i=1}^n$. Let $\hat{p}^* = \frac{1}{n} \sum_{i=1}^n \ybm_i^*$ be the mean of bootstrap sample and $\widehat{se}^* = \sqrt{\hat{p}^*(1 - \hat{p}^*)/n}$ its estimated SE. The distribution of the bootstrap statistic $T^*_n=(\hat{p}^*-\hat{p})/\widehat{se}^*$, conditional on $Y$, approximates the distribution of $T_n$~\cite{hall1988theoretical}.

In practice, we generate $B$ independent bootstrap datasets, $Y^{*1}, \ldots, Y^{*B}$, and construct the bootstrap Studentized confidence interval (a.k.a. bootstrap percentile-t interval):  
\begin{align}
    \mathcal{I}_{\text{S-Boot}} = \left[ \hat{p} - t^*_{\alpha/2} \cdot \widehat{se}(\hat{p}), \, \hat{p} + t^*_{1-\alpha/2} \cdot \widehat{se}(\hat{p}) \right],  
\end{align}
where $t^*_{\alpha/2}$ and $t^*_{1-\alpha/2}$ are the $\alpha/2$ and $1-\alpha/2$ quantiles of the bootstrap samples $T_n^{*b}$ for $1\leq b\leq B$. 

\textbf{Comparison.}
The oscillation phenomenon is commonly observed in confidence intervals~\cite{brown2001interval}, i.e. the actual probability coverage fluctuates depending on the pair $(n,p)$. In many contexts, higher coverage is desirable. However, in RS settings, larger sample sizes $n$ lead to greater computational costs. Thus, we aim to maintain the coverage probability slightly above the nominal level (to ensure reliability) while keeping it as close as possible to this level-excessive coverage would necessitate an impractically large $n$ to achieve precise estimation for all $p\in(0,1)$. 

\begin{figure}[t]
    \centering
    \includegraphics[width=0.9\linewidth]{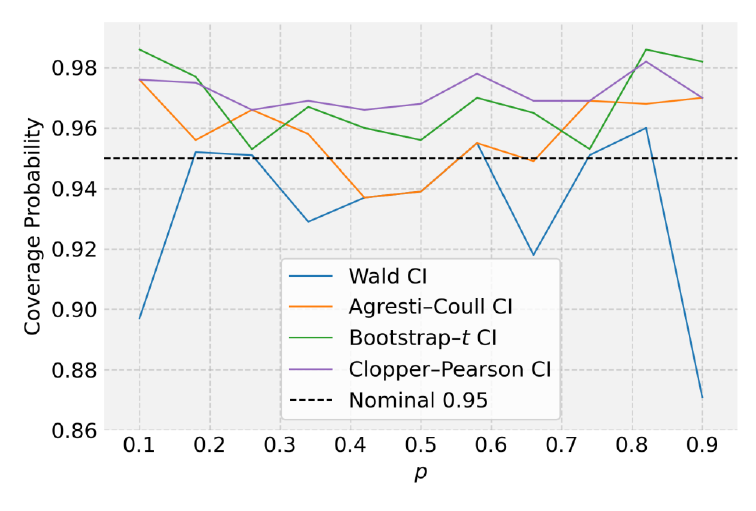}
    \caption{Coverage probability comparison for Wald, Agresti--Coull, Bootstrap-$t$, and Clopper--Pearson confidence interval methods with fixed $n$ = 50 and various $p$.}
    \label{fig:coverage-comparison}
\end{figure}

~\Cref{fig:coverage-comparison} compares the empirical coverage of the four aforementioned confidence interval methods, each of which exhibits \textit{notable shortcomings}. The Wald intervals suffer from severe undercoverage and high instability, while the Agresti--Coull intervals offer limited improvement but still fluctuate, especially for extreme probabilities. The Bootstrap--$t$ and Clopper--Pearson methods provide more stable coverage, yet tend to be overly conservative for large probabilities. \textit{Due to these limitations, we adopt the ACS-Boot interval estimation (\Cref{method}) method, which strikes a better balance between stability and tightness.}

\section{Methodology}\label{method}
The previous section highlights that RS critically depends on accurate yet computationally efficient estimation of class probabilities via confidence intervals. Existing methods, such as the commonly used Clopper–Pearson interval, typically require large sample sizes, imposing substantial computational overhead. To overcome this limitation, we propose the Agresti–Coull Style Studentized Bootstrap (ACS-Boot) confidence interval, a hybrid approach specifically designed to maintain coverage close to the nominal level ($1-\alpha$) with significantly fewer samples. By strategically combining the Agresti–Coull interval’s robustness at probability boundaries and small-sample bias correction with the stable and reliable performance of the Bootstrap–$t$ interval for intermediate probabilities, ACS-Boot achieves accurate coverage across the entire probability spectrum. Moreover, bootstrap resampling leverages existing evaluations $f(x_i)$ , making it computationally more efficient than acquiring additional samples, particularly suitable for robustness certification on resource-constrained devices.

We present the new lower confidence bound based on the ACS-Boot in the certified robustness in \Cref{ACBoot-$t$} and provide theoretical discussions in \Cref{sec:radius_disc} as well as the probability coverage simulation in \Cref{sec:prob_cover}.

\subsection{ACS-Boot Lower Confidence Bound Estimation}\label{ACBoot-$t$}

The strategy of ``adding 2 successes and 2 failures'' enhances stability and improves coverage accuracy. Following \cite{brown2001interval}, the ACS-Boot replaces the standard estimate $\hat{p}_A$ with the Agresti–Coull adjusted rate $\tilde{p}=(k+2)/(n+4)$. This hybrid approach leverages the strengths of both the Studentized Bootstrap interval—which performs well for intermediate probabilities—and the Agresti–Coull interval, which excels when $p$ is near the boundaries ($0$ or $1$). The ACS-Boot confidence interval is defined as:
\begin{align}\label{eq:acs_boot_IC}
    \Ical_{\text{ACS-Boot}} = \left[ \tilde{p} - t^*_{\alpha/2} \cdot \widehat{se}(\tilde{p}), \tilde{p} + t^*_{1-\alpha/2} \cdot \widehat{se}(\tilde{p}) \right],
\end{align}
where $\tilde{p}=(k+2)/(n+4)$ and $\widehat{se}(\tilde{p}) = \sqrt{\tilde{p}(1-\tilde{p})/(n+4)}$ is the adjusted SE. Then, the lower confidence bound for $p_A$ based on the ACS-Boot method is given by:
\begin{align}\label{eq:acsboot_p_A}
    \widehat{\underline{p_A}}^{\text{ACS-Boot}} = \tilde{p}_A - t^*_{\alpha/2}\cdot\widehat{se}(\tilde{p}_A),
\end{align}
where $t^*_{\alpha/2}$ is the $\frac{\alpha}{2}$ quantile of the bootstrap samples $T_n^{*b}, 1\leq b\leq B$.

\begin{figure}[t]
    \centering
    \includegraphics[width=0.9\linewidth]{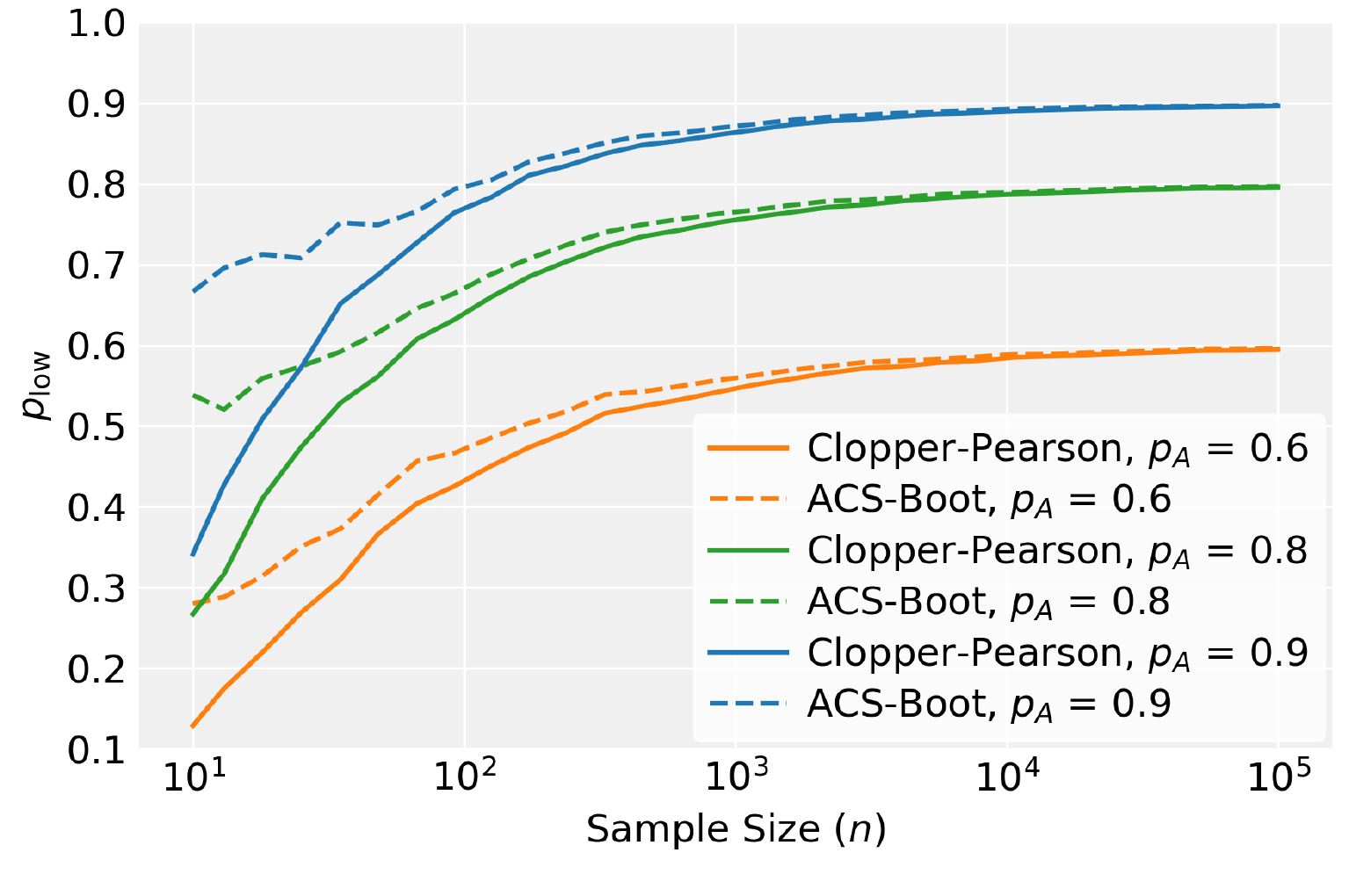}
    \caption{Comparison of lower confidence bounds. 
    Average lower bounds over 100 trials for the Clopper--Pearson and ACBoot-$t$ methods, across different values of \(p_A\) and sample sizes \(n\). }
    \label{fig:lowerbound}
\end{figure}

~\Cref{fig:lowerbound} presents the lower bounds computed using the Clopper-Pearson\cite{cohen2019certified} and the ACS-Boot method. Each point on the curve is obtained by fixing the sample size $n$, conducting 100 repeated trials, and averaging the resulting lower bounds. It is observed that the differences among the methods are small and diminish rapidly as $n$ exceeds 1000.

\subsection{Robustness Radius Estimation}\label{sec:radius_disc}

When certifying robustness, we assume $\underline{p_A}>0.5$; otherwise the classifier abstains from certification. According to Proposition~\ref{prop:radius}, the smoothed classifier $g$ is guaranteed to return class $c_A$ within an $\ell_2$ ball with radius $R=\sigma\cdot\Phi^{-1}(\underline{p_A})$. Using the ACS-Boot lower confidence bound $\widehat{\underline{p_A}}^{\text{ACS-Boot}}$ from \eqref{eq:acsboot_p_A}, the certified radius is estimated as:
\begin{align}
    R(\widehat{\underline{p_A}}^{\text{ACS-Boot}}) = \sigma\cdot\Phi^{-1}(\tilde{p}_A-t^{*}_{\alpha/2}\cdot\widehat{se}(\tilde{p}_A)).
\end{align}

\subsubsection{Statistical Properties}

For continuous distributions with sufficient smoothness, the Bootstrap--$\bm{t}$ method typically achieves second-order accuracy, meaning the error in coverage probability is $\Ocal(n^{-1})$ compare to $\Ocal(n^{-1/2})$ for the standard normal approximation~\cite{hall2013bootstrap}. However, the discreteness of the binomial distribution leads to slower convergence due to lattice effects, causing its convergence rate to match that of normal approximation~\cite{singh1981asymptotic}. Despite this limitation, Bootstrap--$\bm{t}$ is more stable than Wald interval as discussed in \Cref{sec:bi_prop_ci}. 

Furthermore, if $X\sim\text{Binomial}(n,p)$, we have that $\tilde{p}_A = (X+2)/(n+4)=\frac{X}{n}\cdot\frac
{1}{1+4/n}+\frac{2}{n+4}\approx\frac{X}{n}(1-\frac{4}{n})+\frac{2}{n}$ for a large $n$, which implies that 
\begin{align}\label{eq:convergence_p_A_tilde}
    \sqrt{n}(\tilde{p}_A-p)\approx\sqrt{n}(\frac{X}{n}-p)+\Ocal_{P}(n^{-1/2}).
\end{align}
Combining the fact that the Bootstrap-$t$ method is both consistent and first-order accurate for binomial proportions and \eqref{eq:convergence_p_A_tilde}, it follows that the ACS-Boot confidence interval inherits these properties, maintaining both consistency and first-order accuracy.
\begin{proposition}
    Let $Y^*_1,\ldots,Y_n^*$ denotes a random sample from $\text{Bernoulli}(p)$ distribution. Define the adjusted estimator $\tilde{p}=(2+\sum_{i=1}^nY_i^*)/(n+4)$ and let $\widehat{se}(\tilde{p})=\tilde{p}(1-\tilde{p})$ be its estimated SE under the empirical distribution $\hat{F}$. Then the ACS-Boot confidence interval $\Ical_{\text{ACS-Boot}}$, as defined in equation \eqref{eq:acs_boot_IC}, is asymptotically consistent at a level $1-\alpha$.
\end{proposition}

\subsubsection{Certified Radius Reduction}

To analyze the certified radius reduction, we employ an accurate approximation of the inverse standard normal CDF:
\begin{align*}
    \Phi^{-1}(p)=-5.5310\left[(\frac{1-p}{p})^{0.1193}-1\right], \quad p>0.5,
\end{align*}
which leads to our main theoretical result:
\begin{theorem}
    Let $k_A=|\{i:f(x+\varepsilon_i)=c_A\}|$ where $\varepsilon_i\sim\Ncal(0,\sigma^2\Ibf)$ and $p_A=\Pbb(f(x+\varepsilon)=c_A)$. For the ACS-Boot lower confidence bound $\widehat{\underline{p_A}}^{\text{ACS-Boot}}$ defined in \eqref{eq:acsboot_p_A} with $\tilde{p}_A = (k_A+2)/(n+4)$, the certified radius performance ratio at confidence level $1-\alpha$ is:
    with confidence $1-\alpha$, the performance $\phi(p_A)=R(\widehat{\underline{p_A}}^{\text{ACS-Boot}})/R(p_A)$ in the certified radius using the estimator $\widehat{\underline{p_A}}^{\text{ACS-Boot}}$ is given by
    \begin{align*}
        \phi(p_A) = \frac{R(\widehat{\underline{p_A}}^{\text{ACS-Boot}})}{R(p_A)} \approx \frac{1 - \left[\frac{1-\tilde{p}_A + t^*_{\alpha/2}\widehat{se}(\tilde{p}_A)}{\tilde{p}_A - t^*_{\alpha/2}\widehat{se}(\tilde{p}_A)}\right]^{0.1193}}{1 - \left(\frac{1-p_A}{p_A}\right)^{0.1193}}.
    \end{align*}
    The associated performance loss satisfies $1 - \phi(p_A) = \Ocal(n^{-1/2})$.
\end{theorem}

\subsection{Probability Coverage Simulation}\label{sec:prob_cover}

We empirically evaluate the coverage probability of the proposed ACS-Boot method in comparison with the Clopper--Pearson interval. To this end, we conduct simulations under varying true success probabilities $p_A \in \{0.5, 0.55, \dots, 0.99\}$ with fixed sample size $n=1000$, and under varying sample sizes $n \in \{100, 150, \dots, 1000\}$ with fixed $p_A=0.9$. For each setting, we perform repeated binomial sampling and estimate the empirical coverage rate over multiple independent trials with confidence level $1 - \alpha = 0.999$. 

\begin{figure}[htbp]
    \centering
    \includegraphics[width=0.48\textwidth]{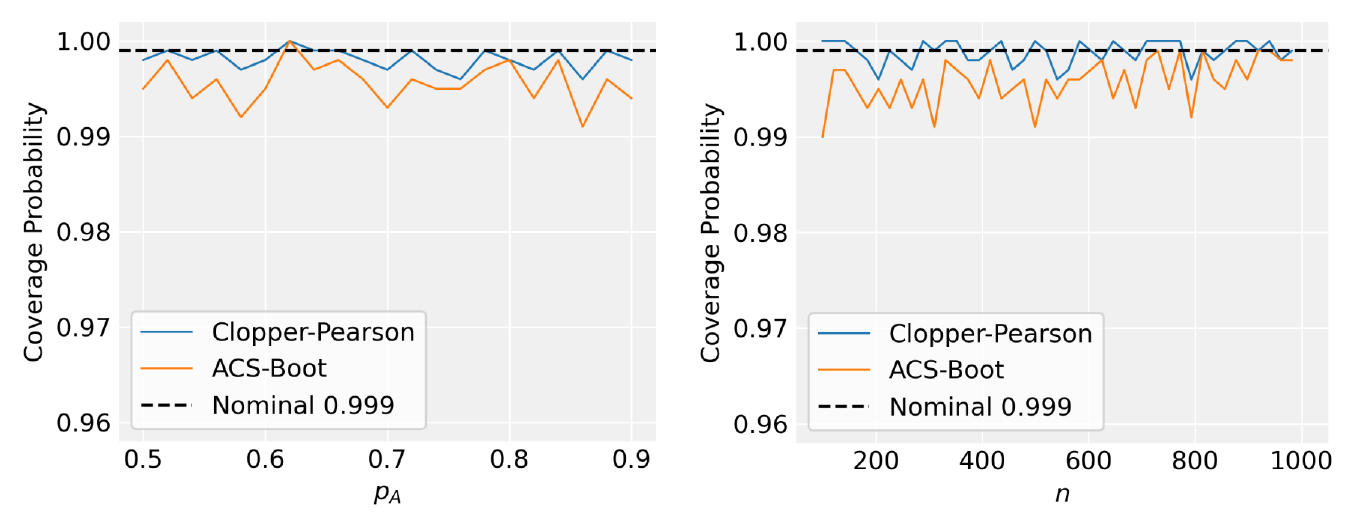}
    \caption{Empirical coverage probability comparison between Clopper--Pearson and ACBoot-$t$. \textbf{Left:} Coverage probability with varying $p_A$. \textbf{Right:} Coverage probability with different sample sizes $n$.}
    \label{fig:coverage_rate}
\end{figure}

The results are shown in ~\Cref{fig:coverage_rate}. Across different values of $p_A$ and $n$, the ACS-Boot method consistently achieves empirical coverage rates that are competitive with Clopper--Pearson. Although Clopper--Pearson is theoretically conservative and typically yields slightly higher coverage rates, the ACS-Boot maintains reasonably tight coverage while providing the advantage of less conservative interval widths, which is particularly beneficial for achieving larger certified radii in RS applications. 

\section{Experiments}
In this section, we first introduce the experimental settings and then validate the performance of the proposed ACS-Boot method across diverse computational environments. Specifically, we conduct experiments on high-performance edge servers equipped with NVIDIA A100-SXM4-80GB GPUs, as well as resource-constrained IoT and mobile devices, including Raspberry Pi 4, and Google Pixel 6, 7, and 9 smartphones.

\subsection{Experimental Settings.}
\noindent \textbf{Datasets.}We conduct experiments on three standard benchmarks: MNIST, CIFAR-10, and ImageNet. MNIST contains 70{,}000 grayscale images from 10 classes, CIFAR-10 comprises 60{,}000 color images across 10 classes, and ImageNet includes over 1.2 million images spanning 1{,}000 categories.

\noindent \textbf{Adversarial Attacks.} We evaluate model robustness under $\ell_p$-bound IFGSM and PGD~\cite{goodfellow2014explaining} attack and patch-based attack following~\cite{chiang2020certified} to perturb localized regions of the input.

\noindent \textbf{DNN Training.} We follow the protocol of Cohen et al.~\cite{cohen2019certified}.
For MNIST, we adopt a standard two-layer neural network; for CIFAR-10, a 110-layer ResNet;
and for ImageNet, a ResNet-50. All models are trained for 100 epochs using the Adam optimizer
with an initial learning rate of 0.1, decayed every 30 epochs. For edge deployment, we use a
quantized SqueezeNet and MobileNetV2 model for CIFAR-10 and retain the two-layer neural network
for MNIST (Since RS provides architecture-independent certification, our evaluation does not depend on specific network architectures).

\noindent \textbf{Evaluation Metrics.}
We evaluate certified robustness and efficiency using three key metrics:
(a) \emph{Certified Model Accuracy (Certified Acc)}, defined as the proportion of test examples whose predictions are provably invariant to all $\ell_2$-bounded perturbations within a given radius, where higher values indicate stronger robustness;
(b) \emph{Certified Radius / Average Certified Radius}, where for each certified example we compute the maximum $\ell_2$-norm radius $R$ such that the prediction remains unchanged for all perturbations $\|\delta\|_2 < R$, and report the average radius across certified samples;
and (c) \emph{Certification Time}, measured as the average runtime required to certify a single test example in seconds, reflecting the computational efficiency of the certification process.

\noindent \textbf{Certification.} We evaluate certified robustness using RS following the \texttt{CERTIFY} procedure~\cite{cohen2019certified}. By default, we set the failure probability to $\alpha = 0.001$, ensuring that the probability of returning an incorrect certified radius is at most 0.1\%. For each input, we use $n_0 = 100$ MC samples to determine the predicted class, and vary the number of samples for certification, $n$, up to $100{,}000$.

\subsection{Performance Comparison on Edge Server}
\begin{figure}[htbp]
\centering
\includegraphics[width=0.48\textwidth]{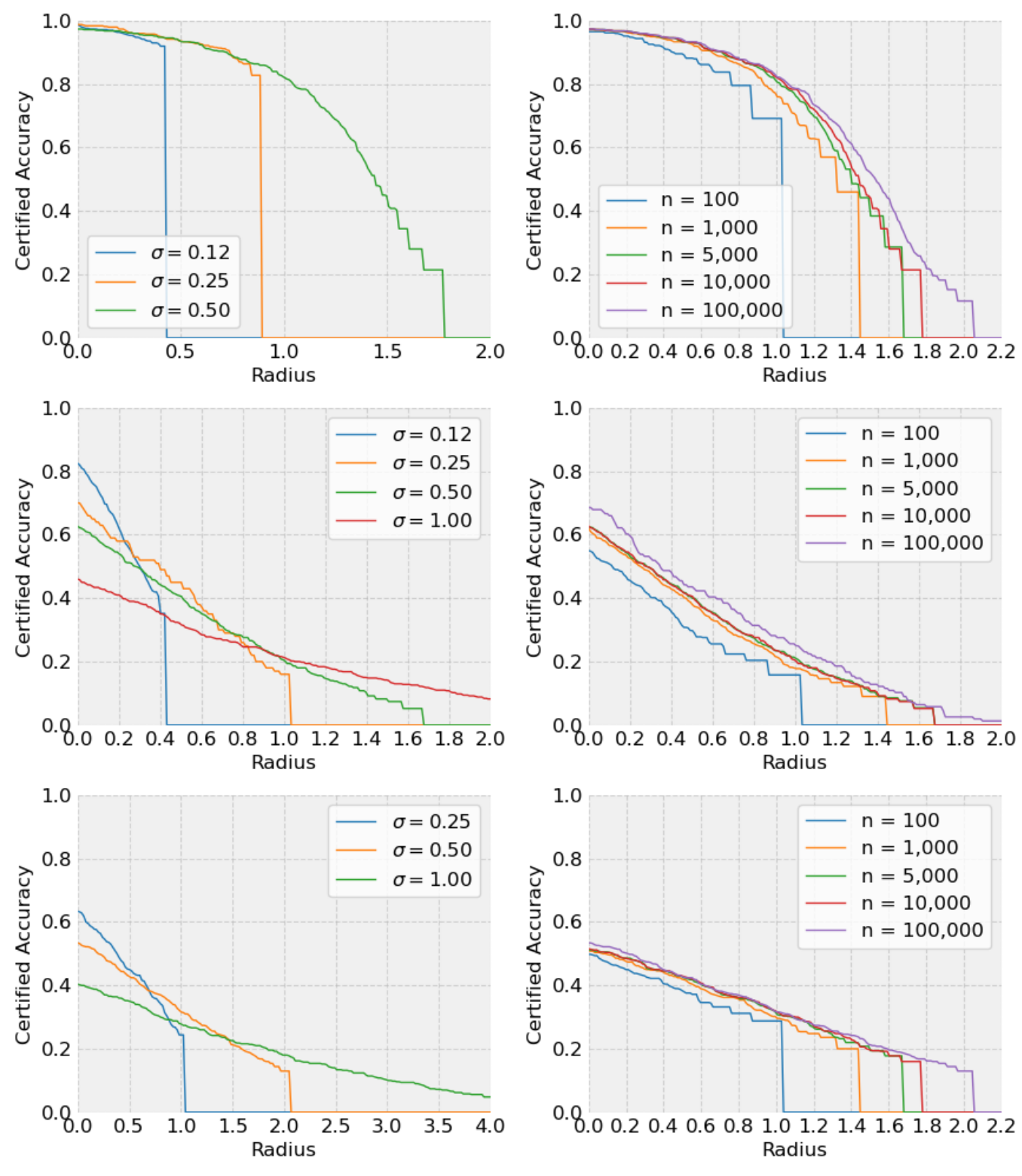}
\caption{Certified accuracy attained by RS using ACS-Boot confidence estimation. \textbf{Top:} Results on MNIST. \textbf{Middle:} Results on CIFAR-10. \textbf{Bottom:} Results on ImageNet. \textbf{Left:} certified accuracy with varying $\sigma$; \textbf{Right:} certified accuracy with varying $n$.}
\label{fig:local}
\end{figure}

\noindent \textbf{Performance of ACS-Boot.} We use the ACS-Boot interval to estimate the lower bound of \( p_A \) and evaluate certified robustness accordingly.~\Cref{fig:local} reports model acc curves on MNIST (top), CIFAR-10 (middle), and ImageNet (bottom).

For MNIST, we vary \(\sigma \in \{0.12, 0.25, 0.5\}\) with fixed \(n=10{,}000\) (left) and \(n \in \{100, 1{,}000, 5{,}000, 10{,}000, 100{,}000\}\) with fixed \(\sigma = 0.5\) (right). Smaller \(\sigma\) yields higher accuracy at small radii, while larger \(n\) improves coverage. For CIFAR-10, similar trends hold: increasing \(\sigma\) enables certification at larger radii but reduces accuracy at smaller ones; increasing \(n\) consistently improves robustness. For ImageNet, we fix \(n = 100{,}000\) and vary \(\sigma\) (left), and fix \(\sigma = 0.5\) while varying \(n\) (right). The results show consistent trade-offs between \(\sigma\), \(n\), and robustness, with diminishing returns for very large \(n\).

Overall, these results demonstrate the stability, adaptability, and effectiveness of ACS-Boot across datasets and parameter configurations.

\begin{table}[t]
\centering
\footnotesize
\setlength{\tabcolsep}{5pt}
\caption{Comparison of average certified radius and certified model accuracy across different sample sizes $n$ on MNIST, CIFAR-10 and ImageNet datasets with $\sigma=0.50$ and $\alpha=0.001$.}
\resizebox{0.48\textwidth}{!}{
\begin{tabular}{ccccc}
\toprule
\textbf{Dataset} & \boldmath{$n$} 
& \multicolumn{2}{c}{\textbf{Certified Radius under Attack (Certified Acc)}} 
& \textbf{Robustness} \\
\cmidrule(lr){3-4}
& & Clopper–Pearson & ACS-Boot & \textbf{Gain} \\
\midrule
MNIST  & 100     & 0.69 (96.6\%)     & 0.93 (96.6\%)     & +34.8\% \\
          & 1000    & 1.08 (97.2\%)     & 1.21 (97.2\%)     & +11.7\% \\
          & 5000    & 1.25 (97.4\%)     & 1.33 (97.4\%)     & +6.4\%  \\
          & 10000   & 1.31 (97.4\%)     & 1.37 (97.4\%)     & +4.5\%  \\
          & 100000  & 1.44 (97.4\%)     & 1.47 (97.4\%)     & +2.2\% \\
\midrule
CIFAR-10  & 100     & 0.49 (54.4\%)     & 0.60 (55.0\%)     & +22.4\% \\
          & 1000    & 0.67 (61.2\%)     & 0.74 (62.0\%)     & +10.4\%  \\
          & 5000    & 0.72 (62.8\%)     & 0.79 (62.8\%)     & +9.7\% \\
          & 10000   & 0.74 (62.8\%)     & 0.80 (62.8\%)     & +8.1\% \\
          & 100000  & 0.79 (68.8\%)     & 0.82 (68.8\%)     & +3.8\% \\
\midrule
ImageNet  & 100     & 0.61 (48.6\%)     & 0.79 (49.8\%)     & +29.5\% \\
          & 1000    & 0.92 (51.0\%)     & 1.02 (51.0\%)     & +10.9\% \\
          & 5000    & 1.06 (51.4\%)     & 1.17 (51.2\%)     & +10.4\% \\
          & 10000   & 1.12 (51.0\%)     & 1.19 (51.6\%)     & +6.2\%  \\
          & 100000  & 1.18 (56.5\%)     & 1.24 (57.4\%)     & +5.1\%  \\
\bottomrule
\end{tabular}
}
\vspace{0.5em}

\noindent
\textit{Note.} \textbf{Robustness Gain} denotes the certified radius improvement of ACS-Boot over Clopper--Pearson at the same $n$.
\label{tab:certified_radius_accuracy_combined}
\end{table}

\begin{table}[t]
    \centering
    \setlength{\tabcolsep}{8pt}
    \caption{Model accuracy under different adversarial perturbations on MNIST, CIFAR-10 and ImageNet datasets ($n{=}100{,}000$ for Clopper--Pearson and $n{=}5{,}000$ for ACS-Boot, $\sigma{=}0.5$). Certification time (in seconds) is reported below.}
    \resizebox{0.48\textwidth}{!}{%
    \begin{tabular}{lllccccc}
        \toprule
        \textbf{Dataset} & \textbf{Patch Size} & \textbf{Adversary} &&
        \multicolumn{1}{c}{\textbf{Clopper-Pearson}} & \multicolumn{1}{c}{\textbf{ADRE}} & \multicolumn{1}{c}{\textbf{ISS}} & \multicolumn{1}{c}{\textbf{ACS-Boot}} \\
        \midrule
        MNIST 
            & $2 \times 2$   & IFGSM && 97.2\% & 97.8\% & 95.8\% & 97.2\% \\
            & $4 \times 4$   & IFGSM && 97.2\% & 97.2\% & 95.6\% & 97.2\% \\
            & $8 \times 8$   & IFGSM && 96.6\% & 96.7\% & 94.2\% & 96.6\% \\
            & $12 \times 12$ & IFGSM && 94.6\% & 95.0\% & 91.9\% & 94.4\% \\
            & Full Image     & IFGSM ($\ell_\infty{=}1/255$) && 97.2\% & 97.0\% & 94.7\% & 97.2\% \\
            & Full Image     & IFGSM ($\ell_\infty{=}4/255$) && 96.0\% & 96.1\% & 92.1\% & 96.0\% \\
            & Full Image     & IFGSM ($\ell_\infty{=}8/255$) && 93.4\% & 92.8\% & 89.8\% & 93.0\% \\
            & $2 \times 2$   & PGD && 95.2\% & 95.8\% & 92.1\% & 95.2\% \\
            & $12 \times 12$   & PGD && 91.3\% & 90.9\% & 86.6\% & 91.3\% \\
            & Full Image   & PGD ($\ell_\infty{=}4/255$) && 90.1\% & 90.1\% & 87.4\% & 90.2\% \\
            & Full Image   & PGD ($\ell_\infty{=}8/255$) && 88.5\% & 88.1\% & 84.2\% & 88.4\% \\
        \midrule
        CIFAR-10 
            & $2 \times 2$   & IFGSM && 63.6\% & 62.1\% & 54.2\% & 62.4\% \\
            & $4 \times 4$   & IFGSM && 56.7\% & 55.0\% & 42.6\% & 54.0\% \\
            & $8 \times 8$   & IFGSM && 45.4\% & 43.2\% & 37.1\% & 43.8\% \\
            & $12 \times 12$ & IFGSM && 38.3\% & 35.7\% & 29.8\% & 35.4\% \\
            & Full Image     & IFGSM ($\ell_\infty{=}1/255$) && 56.7\% & 55.0\% & 46.5\% & 54.0\% \\
            & Full Image     & IFGSM ($\ell_\infty{=}4/255$) && 29.1\% & 27.1\% & 10.0\% & 26.1\% \\
            & $2 \times 2$   & PGD && 96.2\% & 96.4\% & 95.6\% & 96.2\% \\
            & $12 \times 12$   & PGD && 35.0\% & 33.6\% & 25.1\% & 33.2\% \\
            & Full Image   & PGD ($\ell_\infty{=}1/255$) && 49.9\% & 47.8\% & 38.6\% & 47.2\% \\
            & Full Image   & PGD ($\ell_\infty{=}4/255$) && 21.4\% & 18.9\% & 8.3\% & 20.3\% \\
        \midrule
        ImageNet 
            & $2 \times 2$   & IFGSM && 55.8\% & 56.9\% & 42.4\% & 52.9\% \\
            & $4 \times 4$   & IFGSM && 53.1\% & 53.6\% & 40.6\% & 50.6\% \\
            & $8 \times 8$   & IFGSM && 47.3\% & 48.7\% & 37.3\% & 45.0\% \\
            & $12 \times 12$ & IFGSM && 41.5\% & 40.3\% & 33.1\% & 39.4\% \\
            & Full Image     & IFGSM ($\ell_\infty{=}1/255$) && 24.6\% & 20.8\% & 10.2\% & 22.9\% \\
             & $2 \times 2$   & PGD && 52.4\% &52.8\% &40.6\% & 50.9\% \\
            & $12 \times 12$   & PGD && 36.1\% & 35.6\% & 27.4\% & 34.4\% \\
            & Full Image   & PGD ($\ell_\infty{=}1/255$) && 20.5\% & 17.3\% & 7.7\% & 19.6\% \\
        \midrule
        \multicolumn{8}{l}{\textbf{Certification Time on Different Datasets (in seconds)}} \\
        \midrule
        \multicolumn{3}{l}{MNIST}    & \multicolumn{5}{r}{Clopper--Pearson: 0.300 \quad ISS: 0.200 \quad ADRE: 0.300 \quad \textbf{ACS-Boot: 0.015}} \\
        \multicolumn{3}{l}{CIFAR-10} & \multicolumn{5}{r}{Clopper--Pearson: 9.800 \quad ISS: 6.600 \quad ADRE: 9.600 \quad \textbf{ACS-Boot: 0.420}} \\
        \multicolumn{3}{l}{ImageNet} & \multicolumn{5}{r}{Clopper--Pearson: 123.5 \quad ISS: 109.9 \quad ADRE: 122.8 \quad \textbf{ACS-Boot: 5.100}} \\
        \bottomrule
    \end{tabular}}
    \label{tab:certified_accuracy_patch_vs_global}
\end{table}

\noindent \textbf{Comparison with Clopper--Pearson Interval.} We compare the performance of ACS-Boot method against the Clopper--Pearson interval~\cite{cohen2019certified}.~\Cref{tab:certified_radius_accuracy_combined} reports the average certified radius and certified model accuracy under the same sample sizes \( n \). Across MNIST, CIFAR-10, and ImageNet, while maintaining certified model accuracy that is comparable to, or even slightly higher than, that of the traditional Clopper–Pearson method. This improvement is most prominent when \( n \) is small, for instance, on MNIST with \( n=100 \), the certified radius (robustness gain) increases from 0.69 to 0.93 (+34.8\%) with unchanged accuracy (96.6\%). Similar trends are observed on CIFAR-10 and ImageNet, where the robustness gain at \( n=100 \) reaches +22.4\% and +29.5\%, respectively. As \( n \) increases, the performance gap narrows, indicating ACS-Boot's advantage in the low-sample regime where statistical estimation is more challenging.

These certified radii represent the maximum \(\ell_2\)-norm perturbation each method can tolerate while still guaranteeing the same prediction with high probability. For example, on CIFAR-10, ACS-Boot achieves a radius of 0.79 using only \( n=5{,}000 \), whereas Clopper--Pearson requires \( n=100{,}000 \) to reach the same robustness level. This reflects a \textbf{20-time reduction} in sample complexity.

\noindent \textbf{Certification Efficiency and Robustness.} ~\Cref{tab:certified_accuracy_patch_vs_global} evaluates the model accuracy and certification time under adversarial IFGSM and PGD attacks with various patch sizes and global perturbations, comparing our ACS-Boot method with ISS\cite{chen2022input}, ADRE\cite{feng2020regularized} and original Clopper--Pearson~\cite{cohen2019certified} baselines. We set $n = 100,000$ for Clopper--Pearson and  $n = 5,000$ for ACS-Boot.

ACS-Boot consistently achieves model accuracy within 0-3\% of Clopper--Pearson across all datasets and attack settings. Notably, under most conditions including full-image perturbations, ACS-Boot maintains less than 1\% degradation, and in many MNIST cases, it matches Clopper–Pearson exactly. Remarkably, ACS-Boot dramatically reduces certification time without compromising accuracy. On MNIST, ACS-Boot achieves a \textbf{20 times speed-up}, reducing certification time from 0.3 seconds (Clopper--Pearson) to just 0.015 seconds per sample. On CIFAR-10, it delivers a \textbf{23-fold acceleration}, cutting the time from 9.8 seconds to 0.42 seconds. For ImageNet, ACS-Boot attains a \textbf{24 times improvement}, lowering certification time from 123.5 seconds to 5.1 seconds per sample. These substantial efficiency gains, while maintaining high accuracy, make ACS-Boot highly practical for deployment in real-world, resource-constrained settings.

In contrast, ISS, despite its moderate certification time improvements over Clopper--Pearson, exhibits substantial accuracy degradation, highlighting a clear trade-off between speed and accuracy. Conversely, while ADRE slightly boosts accuracy compared to Clopper--Pearson, it fails to improve certification time.

This clearly demonstrates that ACS-Boot provides robust certification comparable to Clopper--Pearson, surpasses ISS in maintaining higher accuracy, and significantly outperforms ADRE in computational efficiency, making ACS-Boot highly suitable for practical, resource-constrained scenarios.

\subsection{IoT Deployment: Raspberry Pi 4.0}
\begin{figure}[htbp]
    \centering
    \includegraphics[width=0.48\textwidth]{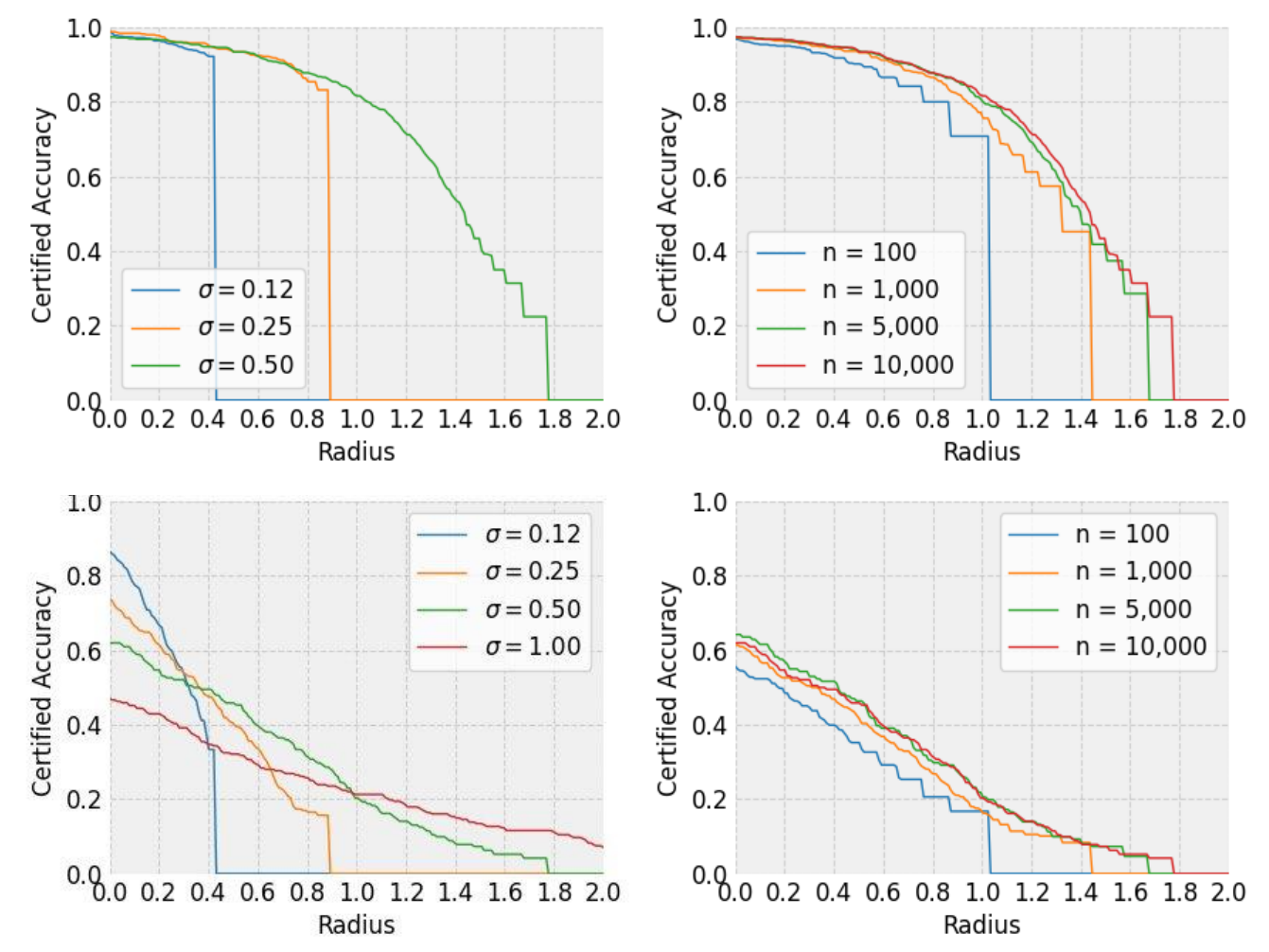}
    \caption{Certified accuracy attained by RS using ACS-Boot confidence estimation on Raspberry Pi 4.0. \textbf{Top:} Results on MNIST. \textbf{Bottom:} Results on CIFAR10. \textbf{Left:} Certified accuracy with different $\sigma$ with $n = 10000$. \textbf{Right:} Certified accuracy with varying $n$ with $\sigma = 0.5$.}
    \label{fig:raspberry pi}
\end{figure}

Following the protocol in~\cite{cohen2019certified}, we evaluate the efficiency of ACS-Boot on Raspberry Pi~4.0. ~\Cref{fig:raspberry pi} shows certified accuracy curves on MNIST (top) and CIFAR-10 (bottom). The \textbf{left} panels vary noise levels $\sigma \in \{0.12, 0.25, 0.5, 1.0\}$, showing that larger $\sigma$ enables certification at greater radii but at the cost of reduced accuracy. The \textbf{right} panels vary sample size $n \in \{100, 1{,}000, 5{,}000, 10{,}000\}$, where larger $n$ improves certified accuracy, particularly at larger radii.

~\Cref{tab:certified_accuracy_patch_vs_global_rap4} compares model accuracy and certification time under IFGSM and PGD patch and global attacks. ACS-Boot (with $n=1{,}000$) achieves accuracy within 1.0--1.3\% of Clopper--Pearson ($n=10{,}000$), but reduces certification time by up to \textbf{10 times} (e.g., 12.1s vs.\ 1.2s on MNIST, 142.8s vs.\ 14.0s on CIFAR-10).

These results demonstrate that ACS-Boot preserves strong robustness while drastically lowering computation, making it well-suited for edge deployment.

\begin{table}[t]
    \centering
    \footnotesize
    \setlength{\tabcolsep}{4pt}
    \caption{Model accuracy under different adversarial perturbations on MNIST and CIFAR-10 datasets ($n{=}10{,}000$ for Clopper–Pearson and $n{=}1{,}000$ for ACS-Boot, $\sigma{=}0.5$). Certification time (in seconds) is reported below.}
    \resizebox{0.48\textwidth}{!}{%
    \begin{tabular}{lllc@{\hspace{6pt}}cc}
        \toprule
        \textbf{Dataset} & \textbf{Patch Size} & \textbf{Adversary} &
        & \multicolumn{2}{c}{\textbf{Model Acc}} \\
        \cmidrule(lr){5-6}
        & & & & Clopper–Pearson & ACS-Boot \\
        \midrule
        MNIST 
            & $2 \times 2$   & IFGSM & & 97.2\% & 97.0\% \\
            & $4 \times 4$   & IFGSM & & 97.0\% & 97.0\% \\
            & $8 \times 8$   & IFGSM & & 96.6\% & 96.2\% \\
            & $12 \times 12$ & IFGSM & & 94.4\% & 93.6\% \\
            & Full Image     & IFGSM ($\ell_\infty{=}1/255$) & & 97.2\% & 97.0\% \\
            & Full Image     & IFGSM ($\ell_\infty{=}4/255$) & & 95.8\% & 95.4\% \\
            & Full Image     & IFGSM ($\ell_\infty{=}8/255$) & & 93.0\% & 92.0\% \\
            & $2 \times 2$   & PGD & & 95.5\% & 95.3\% \\
            & $12 \times 12$ & PGD & & 91.6\% & 91.1\% \\
            & Full Image     & PGD ($\ell_\infty{=}4/255$) & & 91.2\% & 91.0\% \\
            & Full Image     & PGD ($\ell_\infty{=}8/255$) & & 89.9\% & 89.0\% \\
        \midrule
        CIFAR-10 
            & $2 \times 2$   & IFGSM & & 57.4\% & 56.0\% \\
            & $4 \times 4$   & IFGSM & & 53.0\% & 51.0\% \\
            & $8 \times 8$   & IFGSM & & 42.1\% & 40.6\% \\
            & $12 \times 12$ & IFGSM & & 33.7\% & 32.8\% \\
            & Full Image     & IFGSM ($\ell_\infty{=}1/255$) & & 53.0\% & 51.0\% \\
            & Full Image     & IFGSM ($\ell_\infty{=}4/255$) & & 24.9\% & 22.8\% \\
             & $2 \times 2$   & PGD & & 53.4\% & 52.7\% \\
            & $12 \times 12$ & PGD & & 30.1\% & 29.6\% \\
            & Full Image     & PGD ($\ell_\infty{=}1/255$) & & 50.2\% & 49.0\% \\
            & Full Image     & PGD ($\ell_\infty{=}4/255$) & & 21.6\% & 21.0\% \\
        \midrule
        \multicolumn{6}{l}{\textbf{Certification Time on Different Datasets (in seconds)}} \\
        \midrule
        \multicolumn{3}{l}{MNIST} & \multicolumn{3}{r}{Clopper–Pearson: 12.10 \quad \textbf{ACS-Boot: 1.20}} \\
        \multicolumn{3}{l}{CIFAR-10} & \multicolumn{3}{r}{Clopper–Pearson: 142.8 \quad \textbf{ACS-Boot: 14.0}} \\
        \bottomrule
    \end{tabular}}
    \label{tab:certified_accuracy_patch_vs_global_rap4}
\end{table}

\subsection{Mobile Deployment: Google Pixel 6, 7 and 9}
\begin{figure}[htbp]
    \centering
    \includegraphics[width=0.48\textwidth]{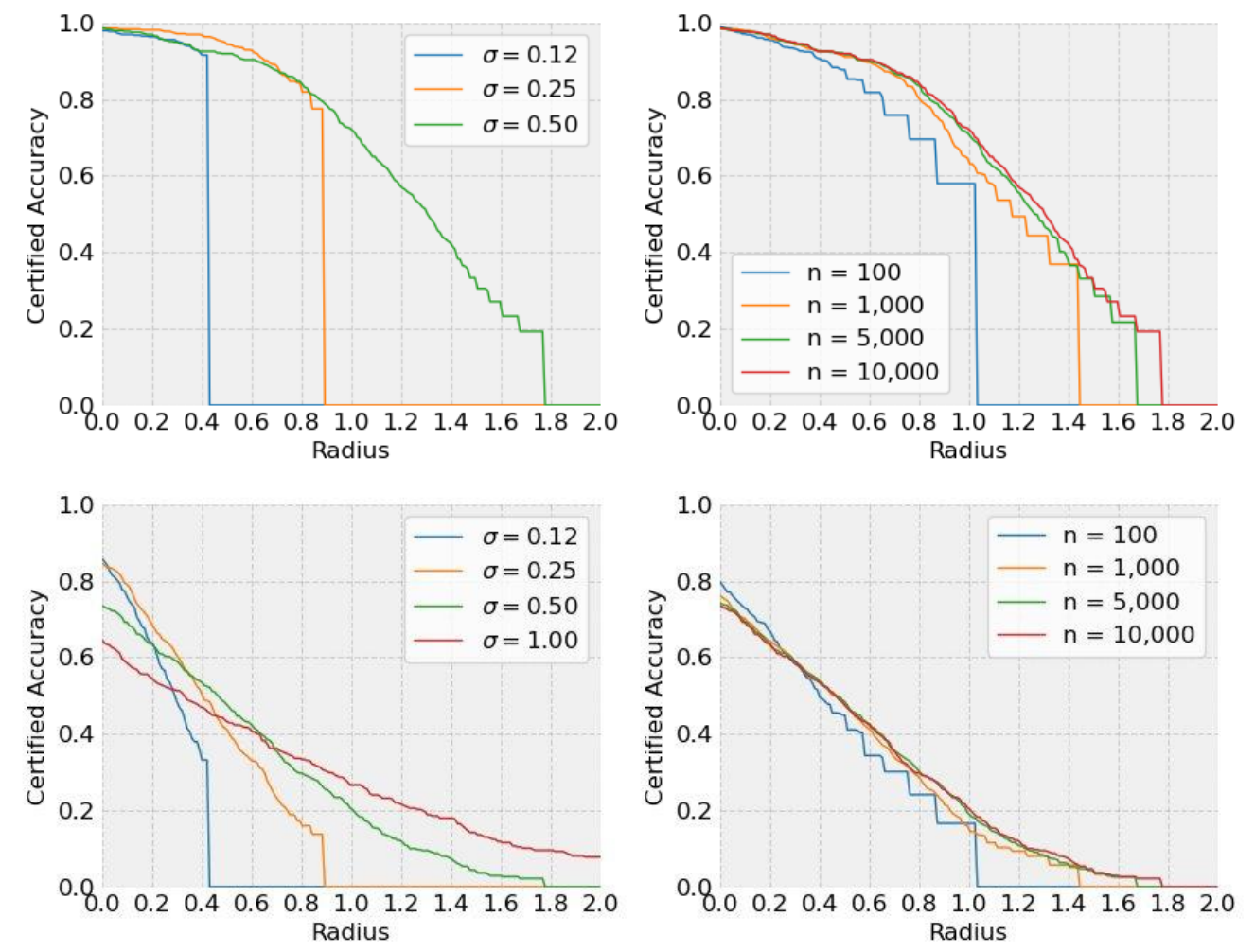}
    \caption{Certified accuracy attained by RS using ACS-Boot confidence estimation on Google Pixel~6. \textbf{Top:} Results on MNIST. \textbf{Bottom:} Results on CIFAR10. \textbf{Left:} Certified accuracy with different $\sigma$ with $n = 10000$. \textbf{Right:} Certified accuracy with varying $n$ with $\sigma = 0.5$.}
    \label{fig:pixel6}
\end{figure}

We further deploy the RS pipeline on Google Pixel~6, 7, and 9 smartphones. ~\Cref{fig:pixel6} shows certified accuracy using ACS-Boot across different noise levels $\sigma$ (left) and sample sizes $n$ (right). Higher $\sigma$ yields larger certified radii but lowers overall accuracy; increasing $n$ leads to larger certified radii, underscoring the role of statistical confidence.

~\Cref{tab:certified_accuracy_patch_vs_global_smartphones} compares model accuracy and certification time across devices. ACS-Boot with $n=1{,}000$ achieves comparable accuracy to Clopper–Pearson with $n=10{,}000$, showing less than 1\% absolute accuracy drop on MNIST and less than 1.2\% on CIFAR-10. However, the certification time is significantly reduced—up to \textbf{10 times faster} on all devices, enabling efficient real-time certification on mobile devices.

\begin{table}[t]
    \centering
    \footnotesize
    \setlength{\tabcolsep}{4pt}
    \caption{Model accuracy under different adversarial perturbations on MNIST and CIFAR-10 datasets ($n{=}10{,}000$ for Clopper–Pearson and $n{=}1{,}000$ for ACS-Boot, $\sigma{=}0.5$). Certification time (in seconds) is reported below.}
    \resizebox{0.48\textwidth}{!}{%
    \begin{tabular}{lllc@{\hspace{6pt}}cc}
        \toprule
        \textbf{Dataset} & \textbf{Patch Size} & \textbf{Adversary} &
        & \multicolumn{2}{c}{\textbf{Model Acc}} \\
        \cmidrule(lr){5-6}
        & & & & Clopper–Pearson & ACS-Boot \\
        \midrule
        MNIST 
            & $2 \times 2$   & IFGSM & & 98.0\% & 97.6\% \\
            & $4 \times 4$   & IFGSM & & 98.0\% & 97.6\% \\
            & $8 \times 8$   & IFGSM & & 98.0\% & 97.6\% \\
            & $12 \times 12$ & IFGSM & & 98.0\% & 97.6\% \\
            & Full Image     & IFGSM ($\ell_\infty{=}1/255$) & & 98.0\% & 97.6\% \\
            & Full Image     & IFGSM ($\ell_\infty{=}4/255$) & & 98.0\% & 97.6\% \\
            & Full Image     & IFGSM ($\ell_\infty{=}8/255$) & & 97.4\% & 97.2\% \\
            & $2 \times 2$   & PGD & & 96.0\% & 95.6\% \\
            & $12 \times 12$ & PGD & & 95.6\% & 95.0\% \\
            & Full Image     & PGD ($\ell_\infty{=}4/255$) & & 95.4\% & 95.0\% \\
            & Full Image     & PGD ($\ell_\infty{=}8/255$) & & 94.0\% & 93.8\% \\
        \midrule
        CIFAR-10 
            & $2 \times 2$   & IFGSM & & 67.3\% & 67.1\% \\
            & $4 \times 4$   & IFGSM & & 60.1\% & 60.1\% \\
            & $8 \times 8$   & IFGSM & & 50.5\% & 49.6\% \\
            & $12 \times 12$ & IFGSM & & 39.8\% & 39.5\% \\
            & Full Image     & IFGSM ($\ell_\infty{=}1/255$) & & 60.1\% & 60.1\% \\
            & Full Image     & IFGSM ($\ell_\infty{=}4/255$) & & 28.7\% & 27.6\% \\
            & $2 \times 2$   & PGD & & 65.2\% & 64.4\% \\
            & $12 \times 12$ & PGD & & 36.1\% & 35.8\% \\
            & Full Image     & PGD ($\ell_\infty{=}1/255$) & & 56.3\% & 55.8\% \\
            & Full Image     & PGD ($\ell_\infty{=}4/255$) & & 26.0\% & 25.5\% \\
        \midrule
        \multicolumn{6}{l}{\textbf{Certification Time on Different Datasets and Devices (in seconds)}} \\
        \midrule
        \multicolumn{2}{l}{MNIST} & \multicolumn{1}{l}{ Google Pixel 6} & & Clopper–Pearson: 3.21 & \textbf{ACS-Boot: 0.40} \\
        \multicolumn{2}{l}{}      & \multicolumn{1}{l}{ Google Pixel 7} & & Clopper–Pearson: 2.94 & \textbf{ACS-Boot: 0.33} \\
        \multicolumn{2}{l}{}      & \multicolumn{1}{l}{ Google Pixel 9} & & Clopper–Pearson: 2.81  & \textbf{ACS-Boot: 0.29} \\
        \midrule
        \multicolumn{2}{l}{CIFAR-10} & \multicolumn{1}{l}{ Google Pixel 6} & & Clopper–Pearson: 36.5 & \textbf{ACS-Boot: 4.83} \\
        \multicolumn{2}{l}{}        & \multicolumn{1}{l}{ Google Pixel 7} & & Clopper–Pearson: 29.7 & \textbf{ACS-Boot: 3.15} \\
        \multicolumn{2}{l}{}        & \multicolumn{1}{l}{ Google Pixel 9} & & Clopper–Pearson: 26.4 & \textbf{ACS-Boot: 3.01} \\
        \bottomrule
    \end{tabular}}
    \label{tab:certified_accuracy_patch_vs_global_smartphones}
\end{table}

\section{Conclusion}
We introduce the Agresti–Coull Style Studentized Bootstrap (ACS-Boot) method as an efficient alternative to Clopper--Pearson for RS. By combining the bootstrap-$t$ framework with Agresti--Coull correction, ACS-Boot achieves significantly larger certified radii, particularly in low-sample regimes, while maintaining valid statistical coverage. Our theoretical analysis formalizes the trade-off between sample size and certified robustness, and empirical results show that ACS-Boot matches the accuracy of Clopper--Pearson with up to 20 times fewer samples, certifies against up to 34\% larger $\ell_2$ perturbations under the same budget, and yields 20-24-fold speedups on MNIST, CIFAR-10, and ImageNet datasets. We further validate its practicality on edge and mobile devices, including Raspberry Pi and Google Pixel smartphones, where it enables fast and reliable certification with 10 times fewer samples and up to 10 times inference speedup. This work bridges the gap between theoretical robustness guarantees and real-world deployment, offering a scalable solution for certifiable defenses in constrained environments.

\section{Limitations and Future Work}

Our current framework is developed under the Gaussian smoothing assumption, which enables certified robustness under the $\ell_2$ norm. Extending the proposed approach to non-Gaussian smoothing distributions, such as Laplace or Uniform noise for $\ell_1$ robustness certification, remains an important direction for future work.

\section{Acknowledgments}
This work was supported in part by the National Science Foundation under Grants SaTC-2439013, CNS-2413009, DGE-2336109, OAC-2320999, IIS-2236578, CNS-2120279, CNS-2153358, and CNS-2245918; by the DoW Center of Excellence in AI and Machine Learning (CoE-AIML) under Contract W911NF-20-2-0277, the DoW Griffiss Institute under Contract Number SA10012022030485, the Commonwealth Cyber Initiative (CCI and COVA CCI), and the University of Texas at El Paso through the University Research Initiative (URI) 2026.

\bibliographystyle{IEEEtran}  
\bibliography{References}

\end{document}